\documentclass{article}
\usepackage[ascii]{inputenc}
\usepackage[T1]{fontenc}
\usepackage{amsmath,amssymb,paralist,stmaryrd,mathtools,tabularx,xcolor}
\usepackage{makeidx}\makeindex
\usepackage{tikz,framed,wrapfig}
\usepackage{amsthm}
\usepackage[define,symbolindex,htmlpopups]{declmath}
\expandafter\ifx\csname opt@preview.sty\endcsname\relax
\usepackage[a4paper,margin=1in]{geometry}
\fi
\usepackage{hyperref}
\hypersetup{pdfborderstyle={/S/U/W 1}}
\usepackage{latexhacks}

\input{macros}

\usetikzlibrary{backgrounds,fit,calc,patterns,decorations,decorations.pathreplacing,positioning,decorations.pathmorphing,intersections,arrows}

\tikzset{>=stealth}
\tikzset{wire/.style={->,>=stealth,thick}}
\tikzset{cwire/.style={->,>=stealth,double,double distance=.5mm,thick}}
\pgfdeclarelayer{background}
\pgfdeclarelayer{bg}
\pgfdeclarelayer{fg}
\pgfsetlayers{background,bg,main,fg}

\newtheorem{lemma}{Lemma}
\newtheorem{theorem}{Theorem}

\AtBeginDocument{
  \ifx\PreviewMacro\undefined\else
  \PreviewMacro*\footnote
  \fi}

\begin{document}

\title{Quantum Position-Verification in the  Plane}
\author{Serge Fehr\\
  {\small Centrum Wiskunde \& Informatica, Amsterdam, The Netherlands}\\
  {\small Mathematical Institute, Leiden University, Leiden, The Netherlands}
  \and
  Dominique Unruh\\
  {\small RWTH Aachen University, Aachen, Germany}\\
  {\small University of Tartu, Tartu, Estonia}}
\date{}

\maketitle
\thispagestyle{empty}

\vspace*{-5mm}

\begin{quote}
  \small \parskip=0pt \parindent=1em
  \textbf{Abstract.}
Most positive results on position-based quantum cryptography (which require some restriction on the adversaries) are rigorously proven only in the $1$-dimensional setting. For instance, in their original paper on the topic, Buhrman et al.~gave a rigorous security analysis for a particular scheme that works in the $1$-dimensional case, while offering only an informal argument for why the obvious extension of the scheme to higher dimensions should still be secure.
As pointed out by \citelink{qpos}{Unruh (Crypto 2014)}, this informal argument
for the higher dimensional case is actually incomplete and does not
lead to a rigorous security proof. A proof for higher dimensions was
left as an open problem.

We make a first step in this direction by providing a rigorous security proof for the $2$-dimensional version of the scheme by Buhrman et al. Our proof is by means of a careful decomposition of spacetime during the execution of the scheme into different regions, which are distinguished by the information that may be present there, and showing that the security of the scheme reduces to a monogamy-of-entanglement game.
Like Buhrman et al., we only assume the absence of pre-shared entanglement
(and we make more precise what that means).

\end{quote}

\section{Introduction}

\paragraph{Background.}
The goal of position-based (quantum) cryptography \cite{chandran09position,buhrman11position} is to let the geographical location of a user (rather than a digital key or a biometric component) be the decisive advantage that equips the user with a certain capability, like to access some service or decrypt an encrypted message. It is crucial to understand here that it is not {\em knowledge} of a certain geographical location that should give the advantage, but {\em being} at that location. The idea for achieving this is to combine distance-bounding methods with cryptographic techniques.

Even though the area is overshadowed by strong negative results \cite{buhrman11position,beigi11simplified}, there are technically interesting positive results that hold under some restriction on the adversaries' capabilities, in particular, when there is a bound on the entanglement that the adversaries may share at a certain point in time. For instance, in their original paper on the topic, Buhrman et al.~\cite{buhrman11position} proposed a simple position-verification scheme $\PV$ under the restriction that the adversaries have ``no pre-shared entanglement'', as phrased there. Like in many other works on the topic, \cite{buhrman11position} focused on the $1$-dimensional setting, where the critical location lies on a line segment, and they offered a rigorous security proof only for that case.
They {\em claimed} security of the multi-dimensional version, but only offered an informal argument to support their claim.
Also in follow-up work by Tomamichel et al. \cite{tomamichel13monogamy}, where the multi-qubit version of $\PV$ was analyzed, only the 1D case was considered and proved.
However, as pointed out by Unruh~\cite{qpos}, a careful inspection shows that the reduction from the higher-dimensional to the 1D case sketched in \cite{buhrman11position} does not work, as it made some unjustified implicit assumptions.
The position verification scheme by Unruh \cite{qpos} does provably work in 3D but is based on
computational hardness assumptions and uses the random oracle heuristic for the proof
(while the protocols from \cite{buhrman11position,tomamichel13monogamy} are information-theoretical).

\paragraph{Our Results.}
In this paper, we prove that the multi-dimensional variant of (the multi-qubit version of) the scheme $\PV$ proposed by Buhrman et al. \cite{buhrman11position} is secure in the 2D case.
(Under the assumption that the provers hold no pre-shared entanglement, as in \cite{buhrman11position}.)
We also point out that new techniques are necessary for proving the 3D case.

\paragraph{The relevance of 2D position verification.}  At the
  first glance, it may seem like 2D position verification is no more
  useful than 1D position verification since we live in the 3D world,
  not in a 2D world.  However, most of our lives take place on an
  approximate plane (the surface of the earth), so verifying positions
  on that plane would often be sufficient. We stress that \emph{our
  protocol is sound in 3D}, the restriction is only that the \emph{alleged
  position} of the prover has to lie on a plane with the verifiers,
  it is not assumed that the dishonest adversaries are located within that
  plane. In addition, we hope that our work is a first step towards
  the development of a 3D protocol/proof under the same assumptions.

\subsection{Related work}

\paragraph{Publishing history.}
To help the reader place this paper relative to related work, we briefly sketch the publishing history of this paper.
The results were presented as a talk at QCrypt 2018 (video recording: \cite{qcrypt-video}).
A writeup that largely matched this version (up to some polishing) has existed since 2018
and was available only on request.
Statements in this work such as ``first proof of\dots'' are relative to the 2018 talk.
In the following, we list results that appeared after the QCrypt version
as subsequent independent work.
However, this eprint (December 2026) is the first textual version that was available without personal request from the authors.
The reader should keep this in mind and interpret the related work accordingly.

\paragraph{Prior work.}
Quantum position verification was first introduced by \cite{kms11};
it is shown however to be impossible without added assumptions, e.g., limitations on
computational runtime or entanglement \cite{buhrman11position,beigi11simplified} (based on \cite{vaidman03instantaneous}).
(Classical position verification is impossible even under computational runtime assumptions  \cite{chandran09position}.)
\cite{buhrman11position} claimed their 1D proof easily extends to higher dimensions;
the subtle flaw in their reasoning was uncovered by Unruh \cite{qpos}.\footnote{%
  That reasoning is not a one-off occurrence. E.g., recently \cite{girish26private} stated
  that the ``$f$-BB84'' quantum position verification protocol is secure in any dimension (Remark 3),
  citing \cite{bluhm22singlequbit} which showed only 1D security.}
\cite{qpos} was the first paper to prove security of a quantum position-verification protocol in higher dimensions (in particular 3D).
It also introduces the spacetime circuit approach we use for formalizing the higher-dimensional case.
However, their protocol relies on computational runtime assumptions, and their proof only works in the random oracle model.
To the best of our knowledge, there is no security proof based only on computational runtime assumptions in the standard model (i.e., without random oracle), for any quantum position-verification protocol.
(\cite{liu22beating} shows a result in the standard model, assuming LWE, but
that result additionally assumes entanglement restrictions.)

Our proof relies strongly on monogamy of entanglement games and the bounds from \cite{tomamichel13monogamy}.

\paragraph{Independent subsequent work on quantum position verification in higher dimension.}
\cite{zhang25infocom} studies quantum position verification protocols in 2D.
However, they do not give security proofs. Instead, they state a necessary condition
(roughly: the only positions at which one can both receive all verifier messages in time, and send all responses in time
are those where the honest prover is), and their analysis is about how to make this area as small as possible.
It remains open whether this condition is \emph{sufficient} for security.
(For the protocol in this paper, for example, this is not known to be a sufficient condition.
For the protocol from \cite{qpos}, it is.)

\cite{kavuri26quantum} presents a quantum protocol based on Bell inequality violations that works in any dimension, but with two verifiers.
Thus the protocol can only establish the prover's position on a line (1D) between the two verifiers, but the claim holds even if that line is embedded in 3D space.
(I.e., an attacker outside the line cannot break the protocol.)
This is analogous to this paper which establishes the prover's position in the plane (2D), even if that plane is embedded in 3D space.

\cite{behera26breaking} presents (besides their main contribution: a novel 1D quantum position verification protocol for LOCC adversaries) a reduction from 1D protocols to higher dimensions.
Their construction does, however, require that the verifiers move before the
protocol run to positions that ensure that the alleged prover position is placed on the line between
the verifiers. (I.e., if the prover is not on the line, we move the line.)

\paragraph{Other later related work.}
\cite{escolafarras26sharp, beigi26norm} improve the bounds from \cite{tomamichel13monogamy}
for monogamy of entanglement games in the case where the measurements are noisy.
While \cite{tomamichel13monogamy} tolerates only 3.7\% noise, these two works improve the bound to an optimal 14.64\%.
This improvement does not affect our results as stated, but if we extend our analysis to the noisy case, these results are what we would likely rely on.

\section{Our Results in More Detail}

We briefly recall (the $n$-qubit version of) the scheme \symbolindexmark\PV$\PV$ for $2$ dimensions; the goal of the scheme is for the prover $P$ to convince the verifiers $V_0,V_1,V_2$ that he is at a claimed position $\pos$.
\begin{framed}
\begin{compactitem}
\item The verifiers choose random $\theta_1,\theta_2,x\in\bits n$ and set $\theta:=\theta_1\oplus\theta_2$.
\item $V_0$, $V_1$ and $V_2$ send their respective messages $\ket\Psi:=\ketbasis x\theta$, $\theta_1$ and $\theta_2$ to $P$, such that they reach position $\pos$ at the same time $t_0$.

  That is, $V_i$ sends at time $t_0-d_i$, where $d_i$ is the distance between $V_i$ and $\pos$.
\item Upon receipt of $\ket\Psi,\theta_1,\theta_2$, the prover $P$ measures $\ket\Psi$ in basis $\theta=\theta_1\oplus\theta_2$ to obtain $x$.
  Then $P$ sends $x$ to $V_1,V_2$.
\item $V_1,V_2$ check whether $x$ is correct and was received (by each verifier) at the right time.

  That is, at time $t_0+d_i$ by~$V_i$.
\end{compactitem}
\end{framed}

\noindent As a matter of fact, this scheme is slightly simpler than the multi-dimensional variant proposed by Buhrman et al., since above we do not require that $P$ sends $x$ to $V_0$ as well. Security of this scheme obviously implies security of the original scheme where $x$ is sent to $V_0$ as well.

\begin{wrapfigure}{r}{0.25\textwidth}
 \centering
 \scalebox{.6}{ \input{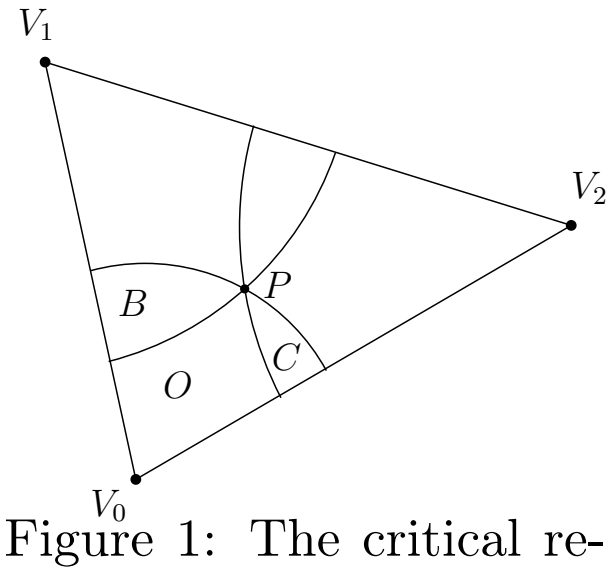} }
 \vspace*{-6mm}
 \caption{The critical regions at time $t_0$. }
 \label{fig:triangle}
\end{wrapfigure}

Before stating and proving our result, we briefly recall why the high level argument of Buhrman et al.\ is not sufficient.%
\footnote{The argument was exemplified in the $3$-dimensional case; we discuss here the $2$-dimensional variant which is easier to illustrate. }
In essence, the argument assumed {\em one} dishonest $\hat P_0$ that is ``close'' to $V_0$, and then makes a case distinction whether $\hat P_0$ is further away from $V_1$ compared to $P$ (and thus $\hat P_0$ would be in $O$ or $C$ in our illustration in Figure~\ref{fig:triangle}), or whether $\hat P_0$ is further away from $V_2$ compared to $P$ (and thus $\hat P_0$ would be in $B$ or $O$).
(Here $P$ refers to the alleged location $\pos$ of the prover.)
In either case, it is then argued that the dishonest provers do not succeed in convincing the verifiers.
This reasoning is incomplete in that it does not take into account the possibility of having dishonest provers in $B$ {\em and} $C$. As will become clear below, this is not just a minor omission, but, as a matter of fact, new techniques are necessary in order to save the argument for higher dimensions.

  \begin{theorem}[informal]
    The above position verification protocol $\PV$ is sound in the following
    sense:
    Assume that the alleged position $\pos$
    of $P$
    is within the triangle spanned by the verifiers $V_0,V_1,V_2$.
    Assume that the  malicious prover has no device at $\pos$,\footnote{But the malicious prover may have more than one communicating device in different other locations.} and
    that the malicious prover holds no quantum state when the protocol begins.
    Then the verifiers accept
    with probability $ \leq \bigl(\frac12+\frac{1}{2\sqrt2}\bigr)^n$.
  \end{theorem}

\noindent
In Sections \ref{sec:circuits}--~\ref{sec:security.proof}, we give a rigorous formalization and proof using the spacetime circuits model \cite{qpos}. Here, we offer a proof sketch that illustrates the idea without spelling out the technical details of spacetime circuits.

\begin{proof}[Proof idea]
We consider a purified version of the scheme, where $V_0$ prepares $n$ EPR pairs, keeps one qubit of each pair and sends the other qubits to $P$, and measures his part later in the basis determined by $\theta$.
It follows from standard reasoning that this EPR version is equivalent to the original version in terms of security.

Let $\ket{\Phi}_{ABCOPR}$ denote the joint state at the time $t_0$ shared between $V_0$ and the dishonest provers, where $A$ refers to $V_0$'s $n$ qubits, $B$ is the part of the state that is located in the region $B$ (in Figure~\ref{fig:triangle}), and similarly for $C$, $O$, and $P$, and $R$ represents everything outside $ABCOP$.%
\footnote{There is no dishonest prover at position $P$, but there may well be a quantum state ``in transit''. }
Note that the state $\ket{\Phi}_{ABCOPR}$ may depend on $\theta = \theta_1 \oplus \theta_2$; indeed, the provers in $B$ may have acted on their part in a way that depends on $\theta_1$, and the provers in $C$ may have acted on their part in a way that depends on $\theta_2$. Furthermore, provers in $R$ may have acted on auxiliary states in a way that depends on $\theta_1$ or $\theta_2$, or even on both.
On the other hand, this is the {\em only} way $\ket{\Phi}_{ABCOPR}$ may depend on $\theta_1$ and $\theta_2$. Formally, this means that  $\ket{\Phi}_{ABCOPR}$ can be decomposed as
$$
\ket{\Phi}_{ABCOPR} = \Bigl( U^{\theta_1}_{B'B'' \to B} \otimes U^{\theta_2}_{C'C''\to C} \Bigr) \bigl(\ket{\varphi}_{AB'C'OP}\otimes\ket{\psi^\theta}_{B''C''R}\bigr)
$$
where $\ket{\varphi}_{AB'C'OP}$ is independent of $\theta_1$ and $\theta_2$, and is entirely determined by the behavior of the provers.%
\footnote{%
While intuitively reasonable, this decomposition is far from obvious. To make the argument formal, we have to split spacetime into various conical regions, and consider states along the surface of a spacetime cone. By using the spacetime circuit model, we can do so without having to involve too much geometry. }
One can now argue that $x_1$, the string sent to $V_1$, must be obtained by acting only on $B$ and some part of $P$ and of $R$, which we call $P'$ and $R'$, respectively; otherwise, the timing constraint will not be satisfied. Similarly, $x_2$ must be obtained by acting only on $C$ and some part of $P$ and of $R$, which we call $P''$ and $R''$ and are {\em disjoint} with $P'$ and $R'$.
Altogether, we see that $x$, $x_1$ and $x_2$ are obtained by measuring different registers of some state: register $A$ in the basis determined by $\theta$, and registers $BP'R'$ and $CP''R''$  arbitrarily depending on $\theta$.
Now, if the registers $BP'R'$ and $CP''R''$ were independent of $\theta$,
  monogamy of entanglement \cite{tomamichel13monogamy} would imply that the probability that both $x_1$ and $x_2$ coincide with $x$ is
exponentially small. Unfortunately, part of those states depends on $\ket{\psi^\theta}_{B''C''R}$ and thus on $\theta$.
To fix this problem, we observe that we may replace $\ket{\psi^\theta}_{B''C''R}$ by $\bigotimes_\theta \ket{\psi^\theta}_{B''C''R}$ (a non-$\theta$-dependent state) and have the measurements applied to registers $BP'R'$ and $CP''R''$ act on the corresponding copy of the registers, given $\theta$.
Then we can use the monogamy of entanglement \cite{tomamichel13monogamy}
to prove $\Pr[x=x_1=x_2]\leq
\bigl(\frac12+\frac{1}{2\sqrt2}\bigr)^n$.
\end{proof}

\noindent
An interesting side product of our proof is that there is actually no need for the honest prover $P$ to send $x$ to $V_0$; it is good enough to send it to $V_1$ and $V_2$. This is in contrast to the protocol from \cite{buhrman11position,tomamichel13monogamy} in the 1D case, where it is crucial that $x$ is sent to $V_0$ as well, and not only to $V_1$.

\section{Going Beyond Two Dimensions}

In three dimensions, things get (even more) complicated. Adding a third dimension to the illustration in Figure~\ref{fig:triangle} by envisioning $P$ to be hovering a bit over the triangle defined by $V_0,V_1,V_2$, and by considering a fourth verifier $V_3$ hovering above $P$, we can then consider the intersections of the now four respective ``event horizons''.  Informally speaking, $B$ then becomes a $3$-dimensional region whose state may depend on $\theta_1$ and $\theta_3$ only, and which can contribute to $x_1$ and $x_3$ only. Similarly, $C$ becomes a region whose state may depend on $\theta_2$ and $\theta_3$ only, and which can contribute to $x_2$ and $x_3$ only. And there is a third region $D$, beneath $P$, whose state may depend on $\theta_1$ and $\theta_2$ only, and which can contribute to $x_1$ and $x_2$ only.%
\footnote{Additionally, there are regions whose state depends on and can contribute to only {\em one} $\theta_i$/$x_i$. }

We can then see that it is necessary (though possibly not sufficient) to solve the following extension of the monogamy-of-entanglement game for proving the 3D case. For an arbitrary state $\rho_{ABCD}$, let $x$ be obtained by measuring $A$ in a basis determined by randomly chosen $\theta$, let $y_1,y_2,y_3$ be obtained by respectively measuring $B,C,D$ arbitrarily depending on $\theta$, and let $x_i$ be computed from the two $y_j$'s with $j \neq i$ (and $\theta$) where $i \in \{1,2,3\}$. What is the maximal probability that $x_1 = x_2 = x_3 = x$?

\section{Circuits in spacetime}
\label{sec:circuits}

We recap the notion of spacetime circuits from \cite{qpos}.

\emph{Spacetime}\index{spacetime} is the set of all locations in space
and time. In the case of \emph{flat spacetime}\index{spacetime!flat}%
\index{flat spacetime} (the only case we consider in this paper),
every event is a pair $(p,t)$,
consisting of a position $p$
in Euclidean space, and a time $t\in\setR$.
(The reader may assume positions to be two- or three-dimensional but
formally our proofs put no restriction on the dimension.)

The geometry of spacetime (to the extent needed here) is described by
a partial order on the events: We say $x$ \emph{causally precedes}%
\index{causally precede}%
\index{precede!causally} $y$ ($x\precede y$)\symbolindexmark{\precede}
iff information originating from event $x$ can reach event $y$. Or in
other words, if you can get from $x$ to $y$ traveling at most the
speed of light.  In flat spacetime, this relation is familiar:
$(x_1,\dots,x_n,t_x)\precede (y_1,\dots,y_n,t_y)$ iff $t_x\leq t_y$
and $\norm{(x_1,\dots,x_n)-(y_1,\dots,y_n)}\leq t_y-t_x$.

Given this relation, we can define the \emph{causal future}%
\index{causal future}%
\index{future!causal} $\future(x)$\symbolindexmark{\future} of an event $x$ as the set of all
events reachable from $x$, $\future(x):=\{y:x\precede y\}$. Similarly, we
define the \emph{causal past}%
\index{causal past}%
\index{past!causal} $\past(x):=\{y:y\precede x\}$.\symbolindexmark{\past}

In flat spacetime, $(p,t)\precede (p',t')$
iff $t'\geq t+d$
where $d$
is the distance between $p$
and $p'$.
(This implies that we choose units so that the speed of light is $1$.)
The causal future of $x=(x_1,\dots,x_n,t)$
is an infinite cone with its point at $x$
and extending towards the future. Thus it is also called a future
\emph{light cone}.%
\index{light cone} Similarly the causal past of $x$
is an infinite cone with its point at $x$ extending into the past.

This language allows us to express quantum computations in space that
do not transfer information faster than light. A \emph{spacetime
  circuit}%
\index{spacetime circuit}%
\index{circuit!spacetime} is a quantum circuit where every gate is at
a particular event. There can only be a wire from a gate at event $x$
to a gate at event $y$ if $x$ causally precedes $y$ ($x\precede y$).
A gate can be an arbitrary quantum operation, including measurements and classical operations.
A wire can be quantum or classical.
As usual, we require that the circuit is acyclic.
(This almost follows from the fact that $\precede$ is a partial order,
except that a partial order does not exclude cyclic dependencies between gates
at the same event.)
Note further that there is no
limit to how much computation can be performed in an instant since
$\precede$ is reflexive.  We can model malicious provers that are not at
the location of an honest prover by considering circuits with no gates
in \symbolindexmark\pregion$\pregion$, where $\pregion$ is a region in spacetime. (This allows for more
finegrained specifications than, e.g., just saying that the malicious
prover is not within $\delta$ distance of the honest prover. For
example, $\pregion$ might only consist of events within a certain time
interval; this means that the malicious prover is allowed to be at any
space location outside that time interval.)  Notice that a spacetime
circuit is also just a normal quantum circuit if we forget where in
spacetime gates are located. Thus transformations on quantum circuits
(such as changing the execution order of commuting gates) can also be
applied to spacetime circuits, the result will be a valid circuit,
though possibly not a spacetime circuit any more.

\section{Formal security claim}

\begin{theorem}
  Assume flat spacetime in $d\geq2$ dimensions.
  Let the alleged position of the prover be
  \symbolindexmark\pos$\pos$,
  and let \symbolindexmark\tzero$t_0$
  be a time.

  Assume that each verifier $V_i$
  sends and receives at the same position (i.e., the verifiers do not
  move during the protocol execution).  Assume that the positions of
  the verifiers do not lie on a line (i.e., they form a nondegenerate
  triangle).  Assume that $V_i$
  sends at time $t_0-d_i$
  and expects a response at time $t_0+d_i$
  where $d_i$ is the distance between $\pos $ and $V_i$.

  Assume that $\pos$ lies in the convex hull of the positions of $V_0,V_1,V_2$ and $\pos\notin\{V_0,V_1,V_2\}$.

  Assume that the (malicious) prover has no gates at
  $(\pos,t_0)$. Assume that the verifiers follow the protocol $\PV$.

  Assume that the malicious prover does not have a quantum state
  before the protocol begins. More precisely, no gate of the malicious
  prover holds quantum data before the first moment when the signal
  from one of the verifiers can reach it.\footnote{This is implicitly
    meant by \cite{buhrman11position,tomamichel13monogamy} when they
    say that no entanglement should occur before the protocol
    start. Note that if we interpret their sentence as: ``no
    entanglement should occur before the time $t$
    where all verifiers send their messages'', then their protocol can
    be broken even in the 1D case as explained in
    \cite{qpos}.}\textsuperscript,\footnote{Actually, our proof just needs
    the weaker (but harder to visualize) condition that no quantum
    data enters the spacetime region $K_0$
    that consists of all events that can be reached by the message
    from $V_0$ but not by the messages from $V_1$ and $V_2$.}

  Then the verifiers accept (i.e., $V_1,V_2$ receive $x$) with probability
  $\leq (\tfrac12+\tfrac1{2\sqrt2})^n\approx 0.85^n$.
\end{theorem}

\section{Security proof}
\label{sec:security.proof}

We first introduce some additional notation.  \symbolindexmark\vsendi$\vsendi$
is the event when $V_i$
sends his message.  \symbolindexmark\futurei$\futurei:=\future(\vsendi)$
(all events that can receive the message from $\vsendi$).
\symbolindexmark\vrcvi$\vrcvi$
is the event when $V_i$
expects to have the malicious prover $P^*$'s response.  \symbolindexmark\pasti$\pasti:=\past(\vrcvi)$
(all events that can send the response to $V_i$ in time).

Let $\{\leq t\}$ be the
set of all events at or before time $t$. Let $\{>t\}$ be the set of
all events after time $t$. Let $\{=t\}$ be the set of all events at
time $t$.

Let $K:=\{\leq t_0\}\setminus(\future_0\cup\future_1\cup\future_2)$.
(I.e., $K$ is the set of all events before $t_0$ that cannot be
reached by any of the verifier messages.)

Let $K_0:=\{\leq t_0\}\cap\future_0\setminus(\future_1\cup\future_2)$,
and analogously $K_1,K_2$. (I.e., $K_i$ is the set of all events
before $t_0$ that can be reached by the message from $V_i$, but not by
the messages of any of the other $V_j$.)

Let
$K_{01}:=\{\leq t_0\}\cap\future_0\cap\future_1\setminus\future_2$,
and analogously $K_{12},K_{02}$. (I.e., $K_{ij}$ is the set of events
before $t_0$ that can be reached by the messages from $V_i$ and $V_j$,
but not by the messages from the other verifier.)

Let $L:=\{> t_0\}\setminus(\past_0\cup\past_1\cup\past_2)$.  (I.e., $L$
is the set of all events after $t_0$ from which we cannot reach any of the
verifiers in time.)

Let $L_0:=\{>t_0\}\cap\past_0\setminus(\past_1\cup\past_2)$,
and analogously $L_1,L_2$. (I.e., $L_i$ is the set of all events
after $t_0$ from which we can reach $V_i$ in time, but not the other verifiers.)

Let $L_{01}:=\{> t_0\}\cap\past_0\cap\past_1\setminus\past_2$, and
analogously $L_{12},L_{02}$. (I.e., $L_{ij}$ is the set of all events
after $t_0$ from which we can reach $V_i$, $V_j$ in time, but not the
other verifier.)

Let $\pregion :=\{(\pos ,t_0)\}$. (I.e., the spacetime region of the honest
prover.)

\begin{lemma}\label{lemma:partition}
  $K,K_i,K_{ij},L,L_i,L_{ij},\pregion$
  (for $i,j=0,1,2$) form a partition of spacetime.
\end{lemma}

(We prove this lemma in \autoref{sec:proof:lemma:partition} below.)

We identify regions of spacetime with the set of gates of $P^*$
located in that region. E.g., $K_1$ refers to all gates in $K_1$.

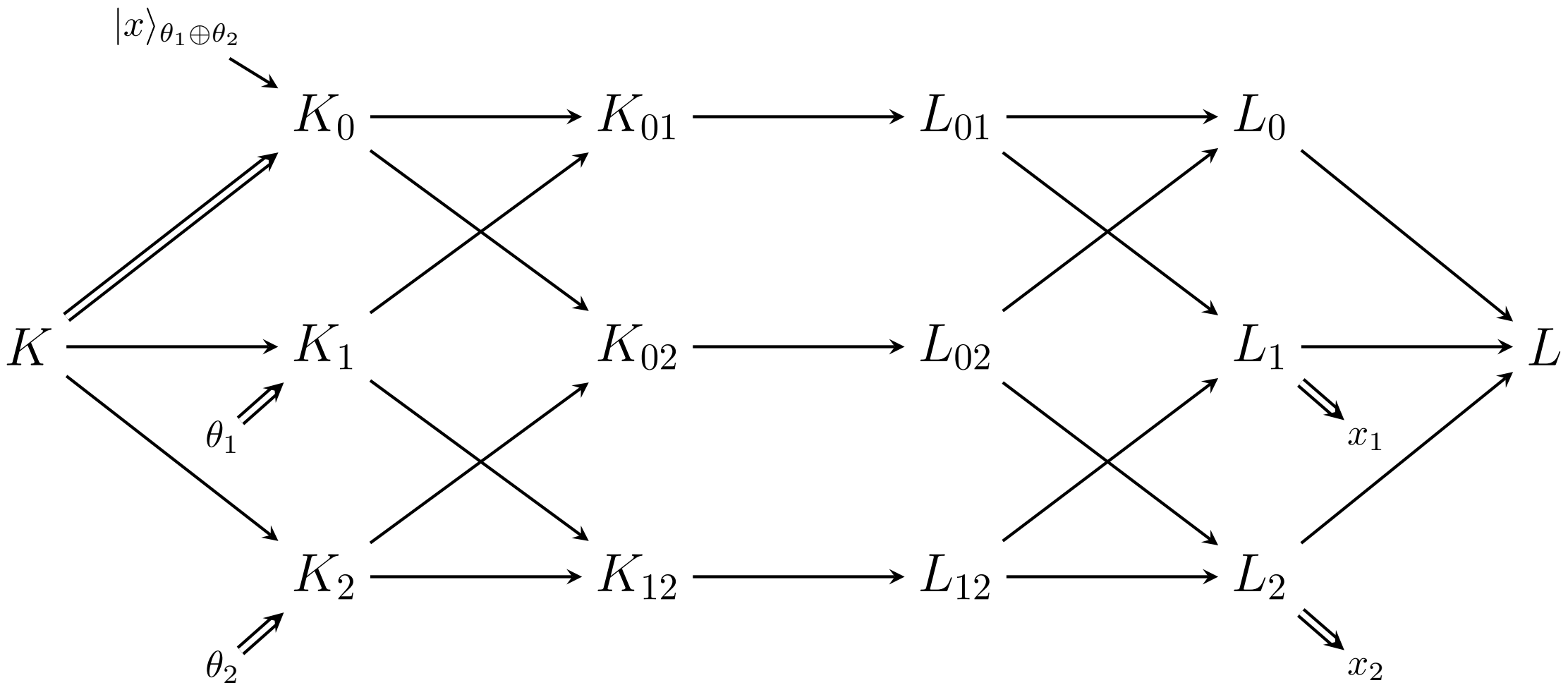
\begin{figure}[t]
  \centering
  \begin{tikzpicture}
    \matrix[column sep=2cm, row sep=1.5cm, font=\Large] {
                     & \node(K0){$K_0$}; & \node(K01){$K_{01}$}; & \node(L01){$L_{01}$}; & \node(L0){$L_0$}; \\
      \node(K){$K$}; & \node(K1){$K_1$}; & \node(K02){$K_{02}$}; & \node(L02){$L_{02}$}; & \node(L1){$L_1$}; & \node(L){$L$}; \\
                     & \node(K2){$K_2$}; & \node(K12){$K_{12}$}; & \node(L12){$L_{12}$}; & \node(L2){$L_2$}; \\
    };
    \node[above left=3mm of K0] (Psi) {$\ket x_{\theta_1\oplus\theta_2}$};
    \node[below left=5mm of K1, inner sep=0pt] (theta1) {$\theta_1$};
    \node[below left=5mm of K2, inner sep=0pt] (theta2) {$\theta_2$};
    \node[below right=5mm of L1, inner sep=2pt] (x1) {$x_1$};
    \node[below right=5mm of L2, inner sep=2pt] (x2) {$x_2$};
    \draw[wire] (Psi) -- (K0);
    \draw[cwire] (theta1) -- (K1);
    \draw[cwire] (theta2) -- (K2);
    \draw[cwire] (L1) -- (x1);
    \draw[cwire] (L2) -- (x2);
    \draw[cwire] (K) -- (K0);
    \draw[wire] (K) -- (K1);
    \draw[wire] (K) -- (K2);
    \draw[wire] (K0) -- (K01);
    \draw[wire] (K0) -- (K02);
    \draw[wire] (K1) -- (K01);
    \draw[wire] (K1) -- (K12);
    \draw[wire] (K2) -- (K02);
    \draw[wire] (K2) -- (K12);
    \draw[wire] (K01) -- (L01);
    \draw[wire] (K02) -- (L02);
    \draw[wire] (K12) -- (L12);
    \draw[wire] (L01) -- (L0);
    \draw[wire] (L01) -- (L1);
    \draw[wire] (L02) -- (L0);
    \draw[wire] (L02) -- (L2);
    \draw[wire] (L12) -- (L1);
    \draw[wire] (L12) -- (L2);
    \draw[wire] (L0) -- (L);
    \draw[wire] (L1) -- (L);
    \draw[wire] (L2) -- (L);
  \end{tikzpicture}
  \caption{\label{fig:circ1}Circuit describing the security game.
    Double lines represent classical wires.
    $x,\theta_1,\theta_2$ are uniformly random.}
\end{figure}

We can decompose the circuit of $P^*$ into circuits
$K,K_0,K_1,K_2,K_{01},K_{02},K_{12},L_0,L_1,L_2,L_{01},L_{02},L_{12},L$. (Note: $\pregion$ does not occur in this list because $\pregion$ contains no gates of $P^*$ by assumption.)
The result is depicted in \autoref{fig:circ1}.

\begin{lemma}\label{lemma:allwires}
  The transitive closure of \autoref{fig:circ1} contains all connections between the
  subcircuits. That is, if there is no \emph{path} from one of the
  subcircuits to another in the picture, then there is no wire from
  any gate in the first subcircuit to any gate in the second
  subcircuit.
\end{lemma}

(We prove this lemma in \autoref{sec:proof:lemma:allwires} below.)

Furthermore, the wires from $K$ to $K_0$ are classical by assumption.

The diagram also includes wires denoting the inputs
$\ket x_{\theta_1\oplus\theta_2}$,
$\theta_1$,
and $\theta_2$
sent by the verifiers to the prover.  Since those inputs are sent at
events $V^+_0,V^+_1,V^+_2$,
respectively, which are in $K_0,K_1,K_2$,
respectively,
we have that the wires from
$\ket x_{\theta_1\oplus\theta_2}$,
$\theta_1$,
and $\theta_2$
go into $K_0,K_1,K_2$, respectively (or their successors).
(The fact that $V_i^+\in K_i$ follows from the triangle inequality
and the fact that $\pos$ is in the triangle $V_0V_1V_2$ but not a vertex.)

Furthermore, we add wires denoting the messages $x_1$
and $x_2$
sent to the verifier $V_1$
and $V_2$,
respectively.  Since $V_1^-,V_2^-$
are in cones $L_1,L_2$,
respectively,
$x_1,x_2$ exit $L_1,L_2$, respectively (or their predecessors).
(The fact that $V_i^-\in L_i$ follows from the triangle inequality
and the fact that $\pos$ is in the triangle $V_0V_1V_2$ but not a vertex.)

This circuit contains the complete execution of our security game
(except for the choice of $\theta_1,\theta_2,x$ which are left
implicit). Thus, all we need to show is that in a quantum circuit of
the form as in \autoref{fig:circ1},
$\Pr[x_1=x_2=x]\leq(\tfrac12+\tfrac1{2\sqrt2})^n$. In particular, from now on we will
not consider the geometric arrangement of the prover's circuit in
spacetime any more, and base our argument simply on the connectivity
of the circuit in \autoref{fig:circ1}.

Currently, the circuit may have wires that correspond
to paths in \autoref{fig:circ1}.
E.g., from $K_1$ to $L_1$ directly.
By inserting additional identity gates, we can break those
wires and rewrite the circuit so that it only contains
wires going from a subcircuit to another subcircuit
if there is a direct arrow in \autoref{fig:circ1}.
We can also ensure that the three inputs go into $K_0,K_1,K_2$ (and not their successors), and that the outputs come out of $L_1,L_2$.
Wires from $K$ to $K_0$ stay classical (as long as we route
wires from $K$ only via $K_1,K_2$, not $K_0$).

We now change the subcircuit $K$.
$K$
has no input, and wires to $K_0,K_1,K_2$.
Let $W_0,W_1,W_2$
denote those wires. $W_0$
is classical. Since $K$
has no inputs, $K$
produces a fixed quantum state $\rho_{W_0W_1W_2}$
on those wires. Since $W_0$
is classical, we can write
$\rho_{W_0W_1W_2}=\sum_wp_w\selfbutter
w_{W_0}\otimes\rho^{(w)}_{W_1W_2}$ where $\tr\rho^{(w)}_{W_1W_2}=1$
and $p_w$
are probabilities.  Then let $K^\bullet$
be a circuit that does the following: It picks $w$
according to the probability distribution $p_w$.
Then it prepares $2^{2n}$
copies of $\rho_{W_1W_2}^{(w)}$
(indexed by the $2^{2n}$
possible values of $\theta_1,\theta_2$)
in registers
$W_1^{(1)},W_2^{(1)},\dots,W_1^{(2^{2n})},W_2^{(2^{2n})}$.
On the wire $W_0$,
it sends $w$.
On the output wire $W_1$ it sends the registers $W_1^{(1)},\dots,W_1^{(2^{2n})}$.
On the output wire $W_2$ it sends the registers $W_2^{(1)},\dots,W_2^{(2^{2n})}$.

Next we change the subcircuit $K_1$. $K_1$ has two inputs: the classical
value $\theta_1$, and the wires coming from $K$. Let $K_1^*$
be a circuit that takes no input $\theta_1$, but that has $2^{2n}$
input wires for each incoming wire (from $K$) that $K_1$ has.
Then $K_1^*$ executes $2^{2n}$ copies of $K_1$, one
for each possible value of $\theta_1,\theta_2$. Each copy of $K_1$ is given
the corresponding value of $\theta_1$ as input, as well as
the corresponding wire from $K$ (out of the $2^{2n}$ wires, the one indexed with $\theta_1,\theta_2$
is used).
The output wires of
$K_1^*$ then carry $2^{2n}$ quantum registers for each quantum register
on the output wires of $K_1$ (one for each possible $\theta_1,\theta_2$).

Analogously, we change $K_2$ into $K_2^*$.

And we change $K_{12}$ into $K_{12}^*$ such that it executes $2^{2n}$
copies of $K_{12}$, one for each combination of
$\theta_1,\theta_2$. Each is given as input the corresponding register
from the $2^{2n}$ registers on the incoming wires from $K_1^*,K_2^*$.
Each output wire of $K_{12}^*$ contains $2^{2n}$ registers.

Analogously, we change $L_{12}$ into $L_{12}^*$.

Furthermore, we change $K_{01},K_{02}$ into circuits
$K_{01}^\circ,K_{02}^\circ$. These take additional inputs $\theta_1$ and
$\theta_2$. Depending on the value of $\theta_1$ and $\theta_2$, they
select the corresponding quantum registers from the incoming wires
from $K_1,K_2$ and feed those registers into $K_{01},K_{02}$ (a single
copy only), respectively. Note that the output wires of
$K_{01}^\circ,K_{02}^\circ$ do not have $2^{2n}$ registers.

Analogously, we change $L_1$, $L_2$ into $L_1^\circ,L_2^\circ$ (they select
the correct register from the incoming wires from $L_{12}^*$).

\begin{figure}[t]
  \begin{tikzpicture}
    \matrix[column sep=2cm, row sep=1.5cm, font=\Large] {
                     & \node(K0){$K_0$}; & \node(K01){$K_{01}^\circ$}; & \node(L01){$L_{01}$}; & \node(L0){$L_0$}; \\
      \node(K){$K^\bullet$}; & \node(K1){$K_1^*$}; & \node(K02){$K_{02}^\circ$}; & \node(L02){$L_{02}$}; & \node(L1){$L_1^\circ$}; & \node(L){$L$}; \\
                     & \node(K2){$K_2^*$}; & \node(K12){$K_{12}^*$}; & \node(L12){$L_{12}^*$}; & \node(L2){$L_2^\circ$}; \\
    };
    \draw[red, dashed, rounded corners=3mm] (K0.north west) -- (K0.north east) -- (K1.east) -- (K2.north east)
    -- (K12.north) -- (L12.north east) -- (L12.south east) -- (K2.south west)
    -- (K.south west) -- (K.north west) --  cycle node[midway, above, sloped]{$X$};
    \draw[red, dashed, rounded corners=3mm] (K02.north west) -- node[above]{$B$} (L02.north east) -- (L2.north east)
    -- (L2.south east) -- (L2.south west) -- (L02.south west) -- (K02.south west) -- cycle;
    \draw[red, dashed, rounded corners=3mm] (K01.north west) -- node[above]{$A$} (L01.north east) -- (L1.north east)
    -- (L1.south east) -- (L1.south west) -- (L01.south west) -- (K01.south west) -- cycle;
    \node[above left=3mm of K0] (Psi) {$\ket x_{\theta_1\oplus\theta_2}$};
    \node[above left=5mm of K01, inner sep=1pt] (thetaK01) {$\theta_1\theta_2$};
    \node[left=5mm of K02, inner sep=0pt] (thetaK02) {$\theta_1\theta_2$};
    \node[left=7mm of L1, inner sep=0pt] (thetaL1) {$\theta_1\theta_2$};
    \node[below left=5mm of L2, inner sep=0pt] (thetaL2) {$\theta_1\theta_2$};
    \node[below right=5mm of L1, inner sep=2pt] (x1) {$x_1$};
    \node[below right=5mm of L2, inner sep=2pt] (x2) {$x_2$};
    \draw[wire] (Psi) -- (K0);
    \draw[cwire] (thetaK01) -- (K01);
    \draw[cwire] (thetaK02) -- (K02);
    \draw[cwire] (thetaL1) -- (L1);
    \draw[cwire] (thetaL2) -- (L2);
    \draw[cwire] (L1) -- (x1);
    \draw[cwire] (L2) -- (x2);
    \newcommand\multi[1]{node[#1,above,sloped,inner sep=1pt]{\tiny$2^{2n}$}}
    \draw[cwire] (K) -- (K0);
    \draw[wire] (K) -- (K1) \multi{midway};
    \draw[wire] (K) -- (K2) \multi{midway};
    \draw[wire] (K0) -- (K01);
    \draw[wire] (K0) -- (K02);
    \draw[wire] (K1) -- (K01) \multi{near start};
    \draw[wire] (K1) -- (K12) \multi{near start};
    \draw[wire] (K2) -- (K02) \multi{near start};
    \draw[wire] (K2) -- (K12) \multi{midway};
    \draw[wire] (K01) -- (L01);
    \draw[wire] (K02) -- (L02);
    \draw[wire] (K12) -- (L12) \multi{midway};
    \draw[wire] (L01) -- (L0);
    \draw[wire] (L01) -- (L1);
    \draw[wire] (L02) -- (L0);
    \draw[wire] (L02) -- (L2);
    \draw[wire] (L12) -- (L1) \multi{very near start};
    \draw[wire] (L12) -- (L2) \multi{near start};
    \draw[wire] (L0) -- (L);
    \draw[wire] (L1) -- (L);
    \draw[wire] (L2) -- (L);
  \end{tikzpicture}
  \caption{\label{fig:circ2}Circuit after first transformation.
    Wires carrying $2^{2n}$ copies of the state are marked with the label $2^{2n}$.  }
\end{figure}
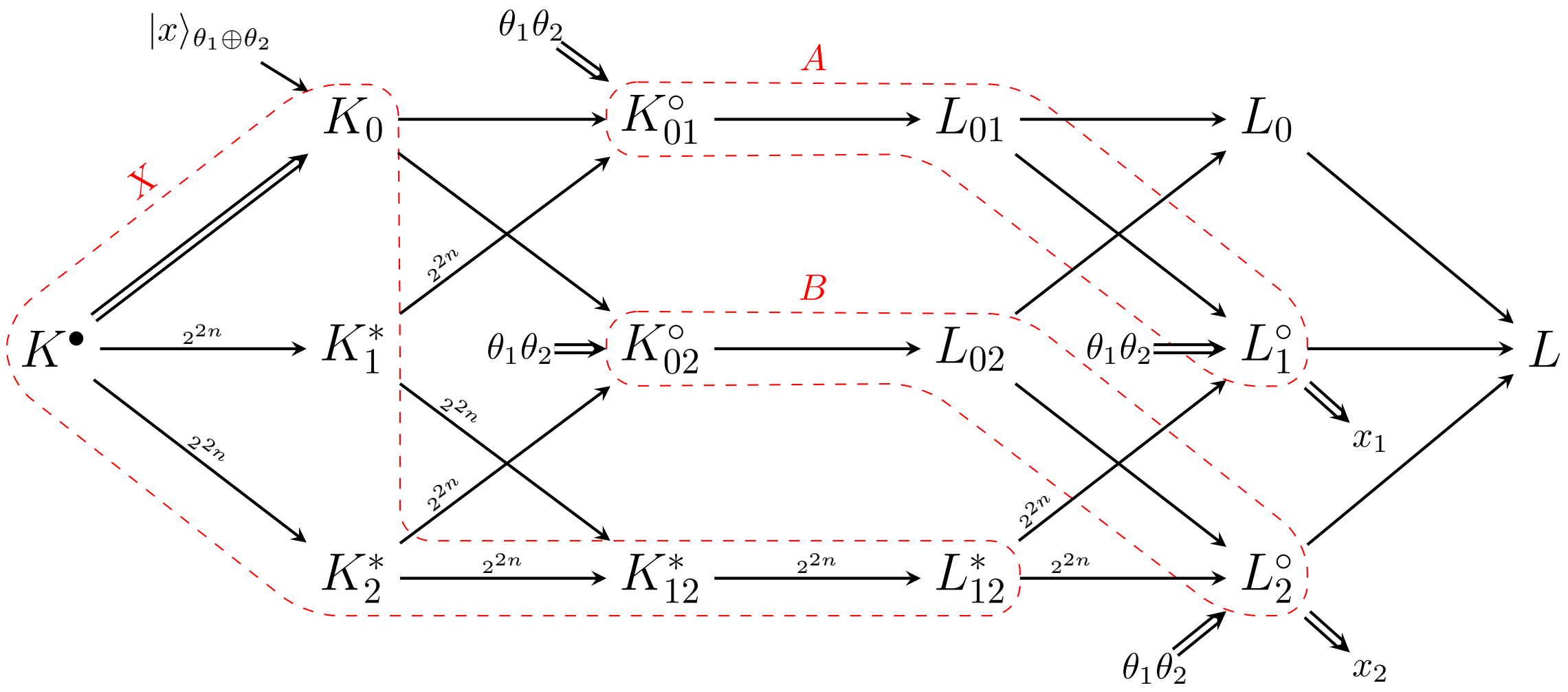

We get the circuit in \autoref{fig:circ2}.

By construction of $K^\bullet,K_1^*,K_2^*,K_{01}^\circ,K_{02}^\circ,K_{12}^*,L_{12}^*,L_1^\circ,L_2^\circ$, the
output of this circuit has the same distribution as before. In
particular, the probability $\Pr[x=x_1=x_2]$ is the same as in the
previous circuit.  (The number of gates has risen
exponentially. However, since our argument below refers to circuits of
any size, this does not pose a problem.)

\begin{figure}[t]
  \centering
  \begin{tabular}{c|c}
  \begin{tikzpicture}
    \matrix[column sep=2cm, row sep=.6cm, font=\Large] {
      & \node (A) {$A$}; \\
      \node (X) {$X$}; \\
      & \node (B) {$B$}; \\
    };
    \node[left=7mm of A] (thetaA) {$\theta_1\theta_2$};
    \node[left=7mm of B] (thetaB) {$\theta_1\theta_2$};
    \node[right=7mm of A] (x1) {$x_1$};
    \node[right=7mm of B] (x2) {$x_2$};
    \node[left=10mm of X] (Psi) {$\ket x_{\theta_1\oplus\theta_2}$};
    \draw[cwire] (thetaA) -- (A);
    \draw[cwire] (thetaB) -- (B);
    \draw[cwire] (A) -- (x1);
    \draw[cwire] (B) -- (x2);
    \draw[wire] (X) -- (A);
    \draw[wire] (X) -- (B);
    \draw[wire] (Psi) -- (X);
  \end{tikzpicture}
      &
  \begin{tikzpicture}
    \matrix[column sep=2cm, row sep=.6cm, font=\Large] {
      & \node (R) {$R$}; & \\
      & \node (A) {$A'$}; & \\
      \node (X) {$X'$}; \\
      & \node (B) {$B'$}; \\
    };
    \node[left=7mm of A] (thetaA) {$\theta$};
    \node[left=7mm of B] (thetaB) {$\theta$};
    \node[left=7mm of R] (thetaR) {$\theta$};
    \node[right=7mm of A] (x1) {$x_1$};
    \node[right=7mm of B] (x2) {$x_2$};
    \node[right=7mm of R] (x) {$x$};
    \node[left=10mm of X] (EPR) {$\ketepr$};
    \draw[cwire] (thetaA) -- (A);
    \draw[cwire] (thetaB) -- (B);
    \draw[cwire] (thetaR) -- (R);
    \draw[cwire] (A) -- (x1);
    \draw[cwire] (B) -- (x2);
    \draw[cwire] (R) -- (x);
    \draw[wire] (X) -- (A);
    \draw[wire] (X) -- (B);
    \draw[wire] (EPR) -- (X);
    \draw[wire] (EPR) -- (R);
    \node[fit=(EPR)(X), draw, rounded corners=3mm, red, dashed, label={[inner sep=0pt]150:\textcolor{red}{$\rho$}}] {};
  \end{tikzpicture}
    \\[5mm]
    (a) & (b)
  \end{tabular}

  \caption{\label{fig:circ3}Circuit after second and third transformation.
  }
\end{figure}
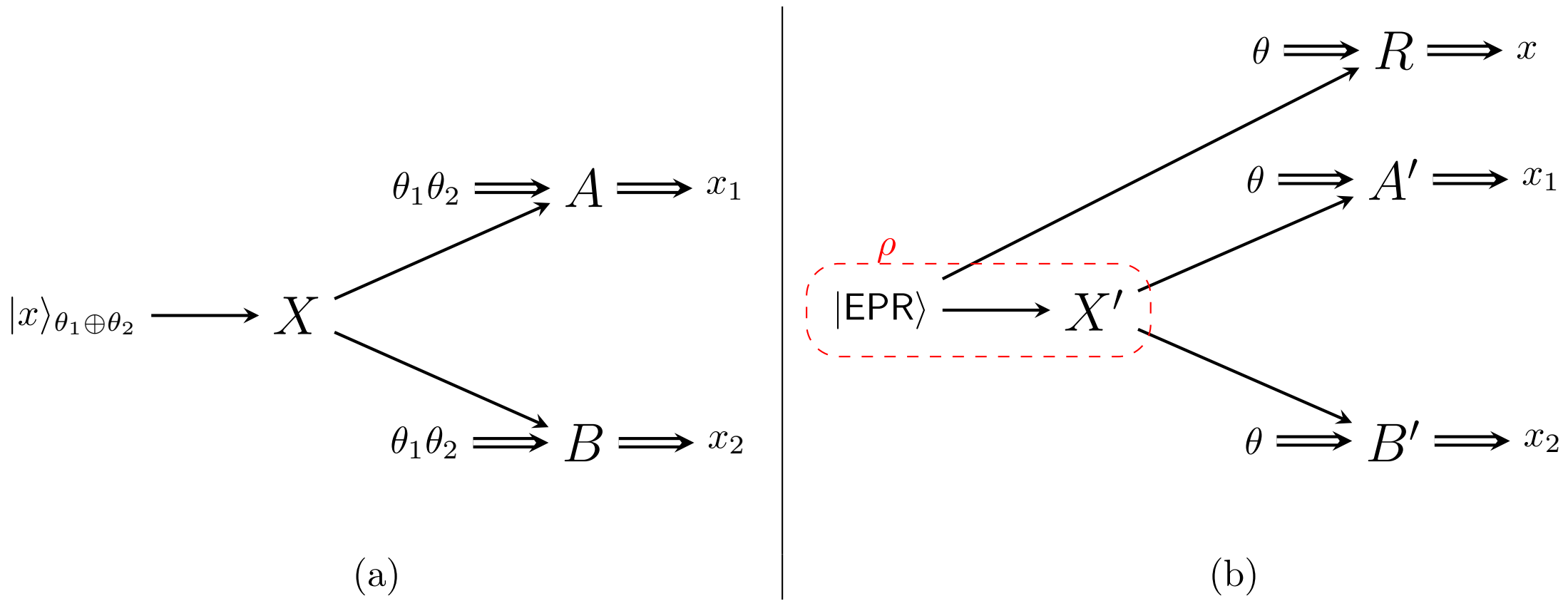

We now combine the subcircuits $K^\bullet,K_0,K_1^*,K_2^*,K_{12}^*,L_{12}^*$ into
a single quantum circuit $X$. We combine the circuits
$K_{01}^\circ,L_{01},L_1^\circ$ into a single circuit $A$. And we combine the
circuits $K_{02}^\circ,L_{02},L_2^\circ$ into a single circuit $B$.
$L_0,L$ do not contribute to the outputs; we drop them.
We then get
the circuit in \autoref{fig:circ3}\,(a).

The probability $\Pr[x=x_1=x_2]$ is still the same.

In \autoref{fig:circ3}\,(a), $x,\theta_1,\theta_2$
are chosen uniformly, and $\ket\Psi:=\ket x_{\theta_1\oplus\theta_2}$
is sent. This gives the same state as choosing $\theta_1,\theta_2$
uniformly, preparing $n$ EPR pairs
\symbolindexmark\ketepr$\ketepr=2^{-n/2}\sum_{x}\ket x\ket x$
and then measuring the second half of $\ketepr$ in basis
$\theta:=\theta_1\oplus\theta_2$
to get $x$.
Furthermore, choosing $\theta_1,\theta_2$
uniformly is equivalent to picking $\theta,\theta_1$
uniformly and setting $\theta_2:=\theta\oplus\theta_1$.
Thus, let $X'$
be like $X$
except that it additionally picks $\theta_1$
uniformly and includes $\theta_1$
in the wires to $A$
and $B$.
Let $A'$
be like $A$,
except that it takes classical input $\theta$
instead of $\theta_1,\theta_2$,
takes $\theta_1$
from the wire from $X'$,
and sets $\theta_2:=\theta\oplus \theta_1$.
And analogously $B'$.
And let $R$
take input $\theta$
and a quantum state, and measure the quantum state in basis $\theta$
and output the measurement outcome $x$.

Then the resulting circuit in \autoref{fig:circ3}\,(b) is equivalent to \autoref{fig:circ3}\,(a) in its output distribution, thus
the probability $\Pr[x=x_1=x_2]$ is still the same.

The circuit \autoref{fig:circ3}\,(b) is a monogamy of entanglement
game in the sense of \cite{tomamichel13monogamy-njp} (the dashed
subcircuit defines the shared state $\rho$
in the monogamy of entanglement game). \cite[Theorem~3]{tomamichel13monogamy-njp} shows that
in such a game,
$\Pr[x=x_1=x_2]\leq  (\tfrac12+\tfrac1{2\sqrt2})^n\approx 0.85^n$.

Thus the probability that the verifiers accept in the original
security game is bounded by $(\tfrac12+\tfrac1{2\sqrt2})^n$, too.

\subsection{Proof of \autoref{lemma:partition}}
\label{sec:proof:lemma:partition}

The sets
$K,K_0,K_1,K_2,K_{01},K_{02},K_{12},L,L_0,L_1,L_2,L_{01},L_{02},L_{12}$
(i.e., all sets listed in the lemma except $\pregion $) are disjoint by definition.

We have
$\mathbf K:=K\cup K_0\cup K_1\cup K_2\cup K_{01}\cup K_{02} \cup K_{12}=\{\leq
t_0\}\setminus (\future_0\cap\future_1\cap\future_2)$
and
$\mathbf L:=L\cup L_0\cup L_1\cup L_2\cup L_{01}\cup L_{02} \cup L_{12}=\{>
t_0\}\setminus (\past_0\cap\past_1\cap\past_2)$
by definition of the involved sets.

$V^-_i$ has time $t_0+d_i$ where $d_i$ is the distance between the verifier $V_i$ and $\pos $.
Furthermore, $\pos $ is in the convex hull of the positions of the verifiers $V_0,V_1,V_2$ which form a nondegenerate triangle.
Thus, the latest event from which all $V_i^-$ can be reached is $(\pos ,t_0)$.
Thus
$ (\past_0\cap\past_1\cap\past_2) \cap \{> t_0\} = \varnothing$. Hence $\mathbf L=\{>t_0\}$.

$V^+_i$
has time $t_0-d_i$
where $d_i$
is the distance between the verifier $V_i$
and $\pos $.
Furthermore, $\pos $
is in the convex hull of the positions of the verifiers $V_0,V_1,V_2$.
Thus, the earliest event which all $V_i^+$
can reach is $(\pos ,t_0)$.
Thus
$ (\future_0\cap\future_1\cap\future_2) \cap \{\leq t_0\} =
\{(\pos ,t_0)\}=\pregion$. Hence $\mathbf K=\{\leq t_0\}\setminus \pregion$.

Hence the complement of $\mathbf K\cup\mathbf L$
is $\pregion$,
thus the sets listed in \autoref{lemma:partition} form a
partition of spacetime.

\subsection{Proof of \autoref{lemma:allwires}}
\label{sec:proof:lemma:allwires}

We show that \autoref{fig:circ1} is complete in the sense that any
wires that exist between subcircuits are depicted in the figure (or
are in the transitive closure of the wires depicted in the figure).

For the wires between the K-cones this is easy: since a wire cannot
leave a (future-directed) light cone, from a K-cone wires can only go
to a K-cone with a superset of the indices (e.g., $K_1$ to $K_{12}$, $K$ to $K_2$, \dots).
This corresponds to the
lines between $K$-subcircuits in the picture.
(By $K$-subcircuits we mean all subcircuits $K,K_i,K_{ij}$.)

Similarly for the wires between the $L$-cones, just in the opposite direction.

What is less trivial is that there are no wires between $K$-subcircuits and
$L$-subcircuits besides the ones drawn. (I.e., besides wires $K_{ij}$ to $L_{ij}$).
Perhaps there
could be wires from e.g. $K_{01}$ to $L_{12}$? For example, it might be possible
that a wire goes from $K_{01}$
to $L_{12}$ through $\pregion $? This does not
seem unlikely at the first glance because $\pregion $ touches both $K_{01}$ and $L_{12}$.
Note that we cannot just argue that $\pregion $ is a ``forbidden area'', because
that only means that there are no gates in $\pregion $, but there could be a
wire crossing $\pregion $ (that would correspond to the fact that malicious
provers are allowed to send photons that cross the honest prover's
location).

So we need to show that indeed there are no wires from any $K$-subcircuit to
any $L$-subcircuit besides what is in the transitive hull of \autoref{fig:circ1}.

Inspecting the edges drawn in the picture, we see that we need to show
that the following
edges do not exist (for all distinct $i,j,k$):
\begin{compactitem}
\item $K_i$ to $L_{jk}$
\item $K_{ik}$ to $L_{ij}$
\item $K_{ik}$ to $L_j$
\end{compactitem}
Since the definitions of the various subcircuits are symmetric in the indices $0,1,2$, without loss of generality,
we only need to exclude the following wires:
\begin{compactitem}
\item $K_2$ to $L_{01}$
\item $K_{01}$ to $L_{02}$
\item $K_{01}$ to $L_2$
\end{compactitem}

By definition of $L_{02}$, $L_2$,
we have that
$L_{02} \cup L_2 \subseteq \past_2$.
So to show that there are no wires from $K_{01}$ to $L_{02}$ or $L_2$, it is
sufficient to show that there are no wires from $K_{01}$ to $\past_2$.

In the following, a ray is a straight line or line segment in spacetime with speed of
light or lower, and a light ray is one with speed of light.
(Stated differently, a light ray is a line along the surface of a light cone,
while a ray may also be on the inside of a light cone.)

Assume  $K_{01}\cap \past_2\neq\varnothing$.
Then, by definition of $\past_2$,  there must be a ray from some $x\in K_{01}$ to $V_2^-$.
Since the event $x$ has time $\leq t_0$, the
ray $x\to V_2^-$ needs to cross the time slice $\{=t_0\}$.
Call that intersection $y$. Because $x \in K_{01} \subseteq \future_0\cap\future_1$,
we have $y \in \future_0\cap\future_1$ as well.
(Since the ray $x\to V_2^-$ cannot leave the future light cones $\future_0$ and $\future_1$.)
Thus $y\in \future_0\cap\future_1\cap\{=t_0\}$.
Furthermore, there is a ray from $y$ to $V_2^-$, hence $y\in \past_2 \cap \{=t_0\}$.
By mirror symmetry along the hyperplane $\{=t_0\}$, we have $\past_2\cap \{=t_0\} = \future_2\cap \{=t_0\}$.
Hence $y\in \future_0\cap\future_1\cap
\future_2\cap \{=t_0\} = \{(\pos ,t_0)\}$. Thus $y = (\pos ,t_0)$.

Since $V_2^-$ expects its data at the earliest possible time at which it could arrive from $(\pos ,t_0)$, a ray
$(\pos ,t_0)\to V_2^-$ must be a light ray. Hence $x\to (\pos ,t_0)$ also must be a
light ray.
(Since $y=(\pos ,t_0)$ lies on $x\to V_2^-$ and hence $x\to (\pos ,t_0)$ and $(\pos ,t_0)\to V_2^-$
are part of the same ray.)
Furthermore, since $x\in \future_0\cap\future_1$, there is a ray from $V_0^+$ to $x$.
Thus we have a path $V_0^+ \to x \to (\pos ,t_0)$ consisting of two rays.
This path must be a ray (i.e., the rays $V_0^+ \to x$ and $x\to (\pos ,t_0)$ go in
the same direction) because otherwise there would be a path from $V_0^+$
to $(\pos ,t_0)$ that is not direct, which violates the fact that $V_0^+\to(\pos ,t_0)$ is a
light ray (you cannot take a roundabout and still catch up with
light).
So $x$ lies on a straight line $V_0^+\to (\pos ,t_0)$.
Analogously, $x$ lies on a straight line $V_1^+\to(\pos ,t_0)$.
Hence $x$ lies on the intersection of those lines, thus $x=(\pos ,t_0)$.
(Recall that $V_0,V_1,V_2$ form a nondegenerate triangle with $\pos$ inside.)
Since $(\pos ,t_0)\notin K_{01}$,
this is a contradiction to $x\in K_{01}$.

So we know that $K_{01}\cap \past_2=\varnothing$.
In particular, there is no wire from $K_{01}$ to $\past_2$ (wires ending in $\past_2$ must start in $\past_2$).
Hence there is no wire from $K_{01}$ to $L_{02}$ or $L_2$.

Furthermore, mirroring spacetime along $\{=t_0\}$ maps $\future_2$ to $\past_2$
and $L_{01}$ into $K_{01}$. Thus $L_{01}\cap\future_2$ maps into $K_{01}\cap \past_2=\varnothing$.
So  $L_{01}\cap\future_2=\varnothing$.
Since $K_2\subseteq \future_2$, this implies that there are no wires from $K_2$ to $L_{01}$.

This concludes the proof of \autoref{lemma:allwires}.

\section*{Symbol index}

\renewenvironment{thesymbolindex}{\begin{center}}{\end{center}}
\renewcommand\symbolindexentry[4]{\noindent\hbox{\hbox to 1.3in{$#2$\hfill}\parbox[t]{3.5in}{#3}\hbox to 1cm{\hfill #4}}\\[2pt]}
\printsymbolindex

\bibliographystyle{alpha}
\bibliography{qpos2d}

\end{document}